# Development of Synthetic Tokamak Diagnostic for Spherical Tokamak Configuration: X-Ray Module

Riddhiman Mondal[1], Shishir Purohit[2,3], M.K. Gupta[2] and Mayank Goswami[1*]

[1]Department of Physics, Indian Institute of Technology Roorkee, Roorkee 247667, Uttarakhand, India
[2]Institute for Plasma Research, Bhat, Gandhinagar 382428, Gujarat, India
[3]Homi Bhabha National Institute, Training School Complex, Anushakti Nagar 400094, Mumbai, India
[*]Email: mayank.goswami@ph.iitr.ac.in

**Abstract:** Imaging diagnostics are among the most important tools for monitoring tokamak plasma but provide line-integrated information along the line of sight. These measurements are decomposed into their integrant via tomographic reconstruction, which requires a forward model that describes how plasma properties manifest in the indirect measurements performed by a synthetic diagnostic. In this work, a forward modelling synthetic diagnostic framework is developed that integrates magnetic equilibrium geometry with Bremsstrahlung and impurity line radiation to generate physics-constrained synthetic 2D images for tangential plasma view. Perturbation in the presence of magnetic islands is also demonstrated based on prescribed safety factor profile. The framework is applied to National Spherical Torus Experiment (NSTX) equilibrium, and the results show that the Bremsstrahlung emissivity in the soft X-ray band (0.1 to 35 keV) peaks at the magnetic axis with the synthetic images sensitive to plasma parameters for different views and resolutions. Line radiation from CVI at 33.7 Å and OVIII at 19.0 Å exhibits spatially localized emissivity that is consistently captured in the resulting synthetic images. The mode dependent perturbation features for magnetic islands are also successfully captured. It provides know perturbation distribution with corresponding synthetic images that will support development and benchmarking of reconstruction algorithm whether it can resolve different perturbed phases. These results establish the framework as a reliable forward modelling tool across different plasma scenarios and viewing configurations, with direct applications in plasma tomography algorithm development, testing and validation.

## 1. INTRODUCTION

The tokamak-based magnetic confinement strategy is one of the most promising approaches for achieving nuclear fusion[1], [2]. Sophisticated diagnostic systems[3], [4] are required for real time monitoring of the tokamak plasma. These diagnostic tools may be subjected to intense heat and particle flux, immense electromagnetic radiation, high magnetic field, limited plasma viewing, and cooling requirements[5], [6], [7]. Additionally, a range of phenomena, localized instabilities, edge-localized modes, and turbulent transport, take place at very small spatial scales and at different frequencies, making adequate spatio-temporal resolution and sensor sensitivities-necessary for any given diagnostic[8], [9]. Furthermore, most diagnostic outputs are raw signals that must be transformed into physical quantities such as electron temperature ($T_e$), density ($n_e$), or magnetic field strength through complex models or calibrations[10]. Any inadequacy may lead to substantial uncertainties, limiting the diagnostic capabilities and, therefore, in some conditions, affecting direct measurements of plasma.

Synthetic diagnostics (SDs) prove useful in this context, simulating virtual diagnostics by leveraging proven computational models coupled with the existing real diagnostic data to infer plasma properties[11], [12], [13]. The SDs provide a common framework for data interpretation and enable advanced inference techniques[14], [15], supporting data assimilation and predictive modelling to improve the plasma monitoring capabilities[16], [17], [18]. Beyond plasma monitoring, it also allows for tokamak design optimization[19], [20], [21], [22]. The SD can generate synthetic signals[23], [24], allowing designers to virtually test the capabilities of the proposed diagnostic, such as optimizing the viewing geometry, sensor placement in the case of the imaging diagnostic which is a significant advantage over physical diagnostics.

High-speed (frame rates upto tens of kHz)[25] imaging systems have enabled acquisition of spatiotemporally resolved images of plasma radiation[26]. These line-integrated measurements along the line of sight (LoS) provide insights into plasma interior, plasma shape, and plasma boundary[27]. Depending on operating wavelength band, imaging diagnostics provide different insights, the plasma interior (magnetic axis location, islands) is majorly studied in the soft X-ray (SX) band[28], [29], whereas the plasma boundary shape is mostly investigated using vacuum ultraviolet (VUV) or visible imaging[30], [31]. These measurements are then subsequently decomposed into their integrant via tomography, performed by an SD to reconstruct 2D or 3D images. This reconstruction process typically involves a forward model, that describes how the plasma properties would manifest in the indirect measurements, and an inverse problem solver, which uses the actual measurements to infer the underlying plasma distribution[32]. In both cases, the SD for imaging diagnostic tries to generate synthetic data to match the experimental one or vice versa.

Previous work on forward modelling has addressed the numerical procedure of LoS integration for torus shaped geometry only[22] using Gaussian and hollow-Gaussian type emissivity as the basis for synthetic image formation, without incorporating magnetic flux surface information, effectively treating the plasma as a geometric volume. This is particularly problematic for spherical tokamaks where the plasma shape deviates significantly from torus shape. Tomography tools such as Tomotok[33], similarly rely only on analytically prescribed emissivity distributions same as above and is tied to specific machine and associated diagnostic configurations, offering limited flexibility across different configurations and viewing geometries, although previous study on forward modelling for tomography have shown improved design over existing one[19]. Moreover, alongside analytically prescribed emissivity distributions, there is a need to account for the key radiation mechanisms governing plasma emission within the modelling framework. This would enable direct coupling between the plasma parameters and the resulting synthetic images, allowing physical interpretation and more realistic representation of the plasma distribution.

This work presents an SD for imaging diagnostics (IDs), designed for spherical tokamaks (also extendable to high aspect ratio tokamaks) to generate the line-integrated images, ID output, for different diagnostic operation scenarios. The framework incorporates magnetic flux surfaces representing plasma equilibrium along with key radiation mechanisms including Bremsstrahlung and impurity (low to mid-Z) line radiation, to generate 2D synthetic images. These specific radiation processes primarily depend on $T_e$ and $n_e$ profile. The SD can take experimental as well as plasma simulated data as inputs, while this study utilizes standard parabolic $T_e$ and $n_e$ profile as primary inputs to ensure its adaptability, not constrained by specific data. It is demonstrated for its application in SX energy band. Magnetic islands are also introduced to realize and observe 3D perturbed phase in 2D synthetic images. The major advantage achieved with this SD lies in its ability to virtually modify the SX imaging diagnostic design parameters such as viewing geometry, sensor placement, resolutions without requiring physical diagnostic.

The article is organized as follows. The X-ray emission physics for the tokamak plasma is defined in subsection 1.1, followed by magnetic islands in subsection 1.2. Section 2 elaborates on the process of integrating the physics emission model with the magnetic field geometry, and synthetic images are being generated for different plasma conditions. The results and discussion are being placed in section 3. The conclusion and future work are being drawn in section 4 and 5 .

## 1.1. Mathematical Background of Radiative Loss Processes

The application of a toroidal electric field creates electromotive force that accelerates charged particles within plasma, facilitating the generation of the toroidal plasma current ($I_P$) required for magnetic confinement[2], [34] as shown in Fig.1.

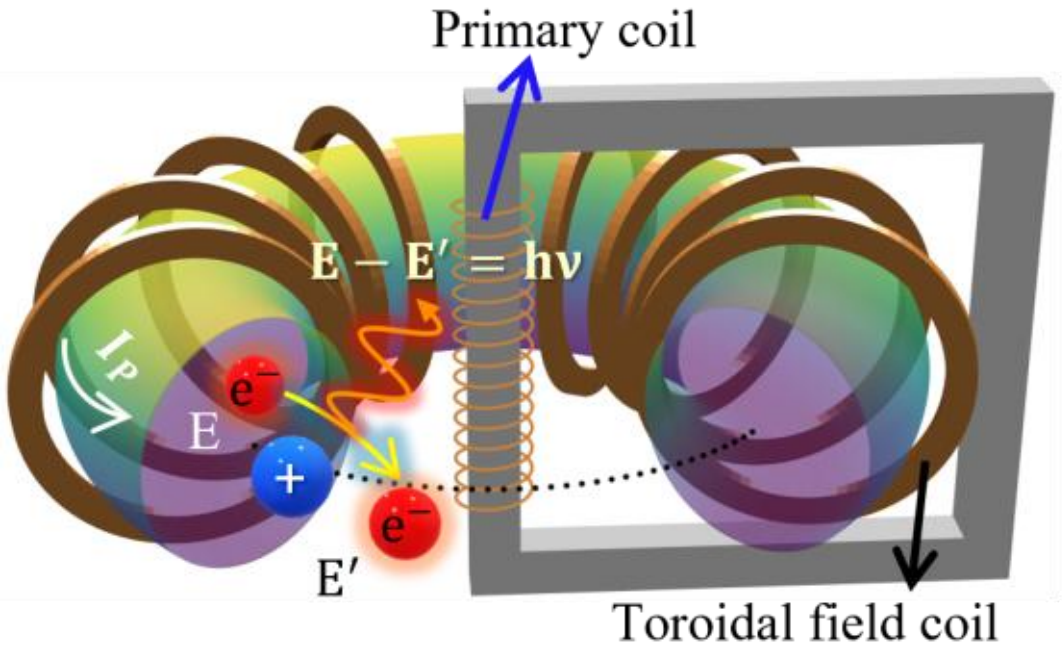

**Fig.1.** Illustration of Bremsstrahlung radiation, with the cut view representing the process within plasma volume.

Consequently, plasma particles, composed of electrons and ions, gets accelerated, and emit electromagnetic (EM) radiation or electrons getting decelerated in the vicinity of heavy ions also emits radiation as illustrated in Fig.1. The resulting emission spectrum depends on the particle energy and is classified as bremsstrahlung, which exhibits a continuous distribution of wavelengths. Further, the impurity ions present in the plasma also contribute to radiative energy loss at characteristic wavelengths, arising from bound-bound electronic transition, known as line radiation.

### 1.1.1. Bremsstrahlung Radiation

The radiant flux $\varepsilon_{b\lambda}$ ($W.cm^{-3}.\ Å^{-1}$), resulting from free-free transition or bremsstrahlung radiation for Maxwellian velocity distribution of electrons, can be expressed as[35], [36]:

$$\varepsilon_{b\lambda} = 1.89 \times 10^{-28}\, n_e^2\, Z_{eff}\, g_{ff}\, T_e^{-1/2}\, \lambda^{-2}\, e^{-12400/(\lambda T_e)} \tag{1}$$

Here, $n_e$ is the number density of electrons ($cm^{-3}$), $T_e$ is the electron temperature (eV), $Z_{eff}$ is effective ion charge number, $g_{ff}$ is the free-free gaunt factor[37], and $\lambda$ is the wavelength in angstrom. Photons of energies 0.1 to 35 keV usually falls in the SX energy band[38]. The $g_{ff}$ in this SX energy band is close to unity[39]. The emissivity, $\varepsilon_b$ , within a finite spectral window, $[\lambda_{min}, \lambda_{max}]$ is obtained by integrating (1) because the line integrated images are not only integrated along LoS but also across wavelength ranges,

$$\varepsilon_b = \int_{\lambda_{min}}^{\lambda_{max}} \varepsilon_{b\lambda}\, d\lambda \tag{2}$$

Substituting (1) into (2) and grouping the wavelength independent terms into the constant $C_0 = 1.89 \times 10^{-28}\, n_e^2\, Z_{eff}\, g_{ff}\, T_e^{-1/2}$, the emissivity can be written as,

$$\varepsilon_b = C_0 \int_{\lambda_{min}}^{\lambda_{max}} \lambda^{-2}\, exp\left(-\frac{12400}{T_e\, \lambda}\right) d\lambda \tag{3}$$

Evaluating the above integral yields:

$$\varepsilon_b = \frac{C_0 T_e}{12400}\left[exp\left(-\frac{12400}{T_e\, \lambda_{max}}\right) - exp\left(-\frac{12400}{T_e\, \lambda_{min}}\right)\right] \tag{4}$$

Substituting the expression for $C_0$ into (4) and rearranging the terms, the emissivity ($W.cm^{-3}$) is obtained as,

$$\begin{aligned} \varepsilon_b = {} & \frac{1.89 \times 10^{-28}\, n_e^2\, Z_{eff}\, g_{ff} T_e^{1/2}}{12400} \times \\ & \left[exp\left(-\frac{12400}{T_e\, \lambda_{max}}\right) - exp\left(-\frac{12400}{T_e\, \lambda_{min}}\right)\right] \end{aligned} \tag{5}$$

All these quantities $n_e$, $T_e$ and $\varepsilon_b$ are parameterized using normalized radius, $\rho$ and is defined as,

$$\rho = \sqrt{\frac{\psi - \psi_0}{\psi_b - \psi_0}} \tag{6}$$

where, $\psi$ denotes the magnetic flux as described in section IV; $\psi_0$ and $\psi_b$ represents the magnetic flux at the location of magnetic axis and at the last closed flux surface (LCFS), respectively.

### 1.1.2. Impurity Line Radiation

Line radiation in fusion plasmas arises from bound-bound electronic transitions between discrete atomic energy levels. These transitions are functions of density of impurity ions, electron temperature, and rate at which transitions take place from higher state to lower state. Measurement of line emission intensity provides information about the concentration of a specific impurity species at a given plasma location. Under the coronal approximation[40], the measured line intensity for a transition $i^{th} \rightarrow j^{th}$ state is given by

$$I = \frac{1}{4\pi} \int n_q n_e Q_{ij} \, dl \tag{7}$$

Here, $n_q$ is the ground state ion density of a particular charge state, which is the product of electron density, fractional abundance of that charge state ($f_q$) and percentage concentration of that ion species. $Q_{ij}$ is the excitation rate coefficient. The emissivity can be written as[41]:

$$\varepsilon_{ij} = \left(\frac{n_x}{n_e}\right) n_e^{\text{int}} f_q(\rho) n_e(\rho) Q_{ij} \tag{8}$$

$n_e^{\text{int}}$ is the line integrated electron density along the plasma profile. $n_x/n_e$ is the fraction of impurity relative to electron density. Information about $f_q$ and $Q_{ij}$ is provided by Atomic Data and Analysis Structure (ADAS) and National Institute for Fusion Science (NIFS) database[42], [43].

## 1.2. Magnetic Islands

The helicity (pitch) of magnetic field lines on constant flux surface in a tokamak is characterized by the safety factor $q$, defined as the weighted ratio of the toroidal and poloidal magnetic field components[44]. When the safety factor assumes a rational value $q = m/n$ with $m$ and $n$ denoting the poloidal and toroidal mode numbers, respectively, a magnetic field line retraces itself after completing $m$ toroidal and $n$ poloidal turns[45]. For a given magnetic equilibrium, the plasma is described by a radial safety factor profile $q(\rho)$, where $\rho$ is the normalized radius, equal to zero at the magnetic axis and unity at the LCFS. At radial locations $\rho_{m/n}$, where safety factor satisfies $q(\rho_{m/n}) = m/n$, the corresponding rational flux surfaces are unstable to perturbations, resulting in the formation of magnetic islands (MIs)[46]. These MIs come with distinct set of nested magnetic flux surfaces with their own magnetic axes known as O-points[47], encapsulated within the main plasma but separated by separatrix crossing at the X-points[48], as illustrated on the right side of Fig.2, and the nested flux surfaces of the MIs are highlighted that can be observed in the same figure.

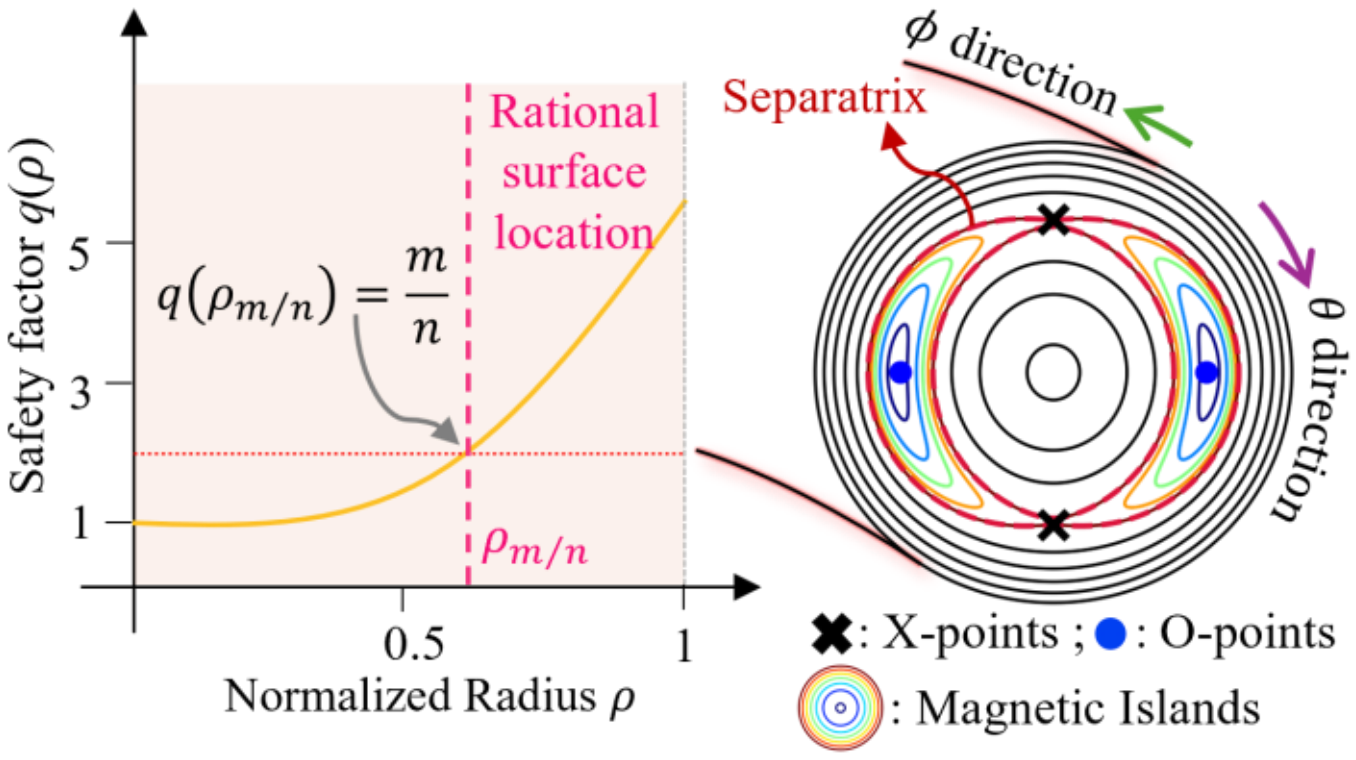

**Fig.2.** Left: Schematic representation of island formation at rational surface. Right: Magnetic islands over poloidal cross-section.

Within this region, the radial profiles of $T_e$ and $n_e$ tend to flatten across the island[49]. Since the SX emissivity $\varepsilon_b$ is a strong non-linear function of these parameters ($\varepsilon_b \propto n_e^2 T_e^{1/2}$), this flattening manifests as perturbation in the emissivity field[50], [51]. This perturbed emissivity can be represented analytically by introducing perturbations to the equilibrium flux surfaces with a helical dependence of the form $exp[-i\,(m\theta + n\phi)]$[52]. Such a formulation allows the island parameters, including the mode numbers $m, n$, radial location, and island width, to be described in a controlled manner. The corresponding perturbation within the emissivity field can be expressed as:

$$\varepsilon_{m,n} = exp\left[-\left(\frac{\rho - \rho_{m/n}}{\Delta\rho}\right)^2\right] \cdot exp[-i(m\theta + n\phi + \theta_0)] \tag{9}$$

Here, $\theta$ and $\phi$ are poloidal and toroidal angle, respectively, $\theta_0$ is the phase and $\Delta\rho$ is the width of the perturbations.

## 2. METHODOLOGY

The synthetic diagnostic (SD) framework developed in this work maps the radial emissivity profiles, described in subsections 1.1 and 1.2, onto the flux surfaces and generates synthetic images. This is achieved through: (i) construction of plasma equilibrium profiles (flux surface generation) representing a particular magnetic equilibrium, and (ii) forward modelling in which the emissivity representing different radiation mechanism are mapped onto 2D poloidal flux surfaces, extruded to a 3D plasma volume, and generating synthetic diagnostic signals through line of sight (LoS) integration through plasma volume as discussed below.

### 2.1. Flux Surface Generation

A fundamental prerequisite for the SD is a reference plasma state derived from a magnetic equilibrium. In axisymmetric systems this equilibrium is described by the Grad-Shafranov (GS) equation,

$$\Delta^* \uppsi = -\mu_0 R^2 \frac{dp}{d\uppsi} - F \frac{dF}{d\uppsi} \tag{10}$$

where the flux operator is defined as

$$\Delta^* \equiv R \frac{\partial}{\partial R} \left( \frac{1}{R} \frac{\partial}{\partial R} \right) + \frac{\partial^2}{\partial Z^2} \tag{11}$$

, and $\uppsi$ is the magnetic flux surfaces, $p$ is the plasma pressure and $2\pi F$ is the net poloidal current flowing in the plasma and toroidal field coils. Both $p$ and $F$ are free functions of $\uppsi$. Equation (10) can be expressed in a nondimensional/normalized form by introducing $R = R_0 X$, $Z = R_0 Y$, $\uppsi = \uppsi_0 \psi$ where $\uppsi_0$ is an arbitrary constant and becomes:

$$X \frac{\partial}{\partial X} \left( \frac{1}{X} \frac{\partial \uppsi}{\partial X} \right) + \frac{\partial^2 \uppsi}{\partial Y^2} = -\frac{\mu_0 R_0^4}{\uppsi_0^2} X^2 \frac{dp}{d\uppsi} - \frac{R_0^2}{\uppsi_0^2} F \frac{dF}{d\uppsi} \tag{12}$$

For most choices of $p$ and $F$ the GS equation has to be solved numerically. The Solov’ev profile was adopted as it gives analytic solution to the GS equation, making it well suited for SD framework development and is given as:

$$\mu_0 \frac{R_0^4}{\uppsi_0^2} \frac{dp}{d\psi} = -C, \qquad F \frac{R_0^2}{\uppsi_0^2} \frac{dF}{d\psi} = -A \tag{13}$$

where $A$ and $C$ are constants. Introducing (13) in (12), the GS equation becomes linear, inhomogeneous partial differentiable equation that is exactly solvable analytically. Following the procedure described in[53] the solution using Solov’ev profile can be obtained as

$$\psi(X, Y) = \frac{A}{2} X^2 \ln X + \frac{1 - A}{8} X^4 + \sum_{j=0}^{N} c_j \psi_j \tag{14}$$

In this work, the solution is obtained for the configuration with single null divertor for which summation over $j$ in (14) runs from 0 to 11. The coefficients, $c_j$ , are determined by applying boundary conditions, including the boundary conditions at X-points[53] , and that needs few pre-described parameters.

To demonstrate the SD framework, flux surfaces are generated using parameters representative of NSTX spherical tokamak with an aspect ratio of 1.25. These parameters are listed in table 1 and the generated flux surface ($\psi$) in the poloidal $(X = R/R_0, Y = Z/R_0)$ plane is shown in Fig. 3.

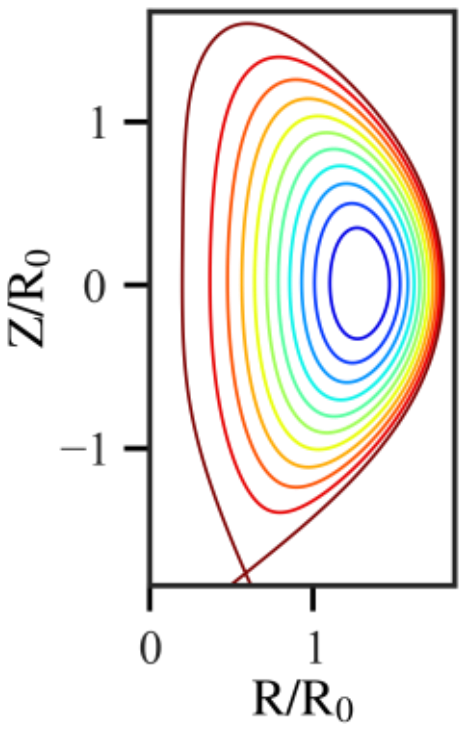

**Fig.3.** Flux surfaces of the tokamak

**Table 1** Parameters used for flux surface generation[53]

| Parameters | Values |
| --- | --- |
| Major radius ($R_0$) | 0.85 m |
| Minor radius ($a$) | 0.68 m |
| Triangularity ($\delta$) | 0.50 |
| Elongation ($\kappa$) | 2.00 |
| $A$ | $-0.20$ |
| Inverse aspect ratio ($\epsilon$) | 0.8 |

## 2.2. Forward Modelling Pipeline and LoS Integration

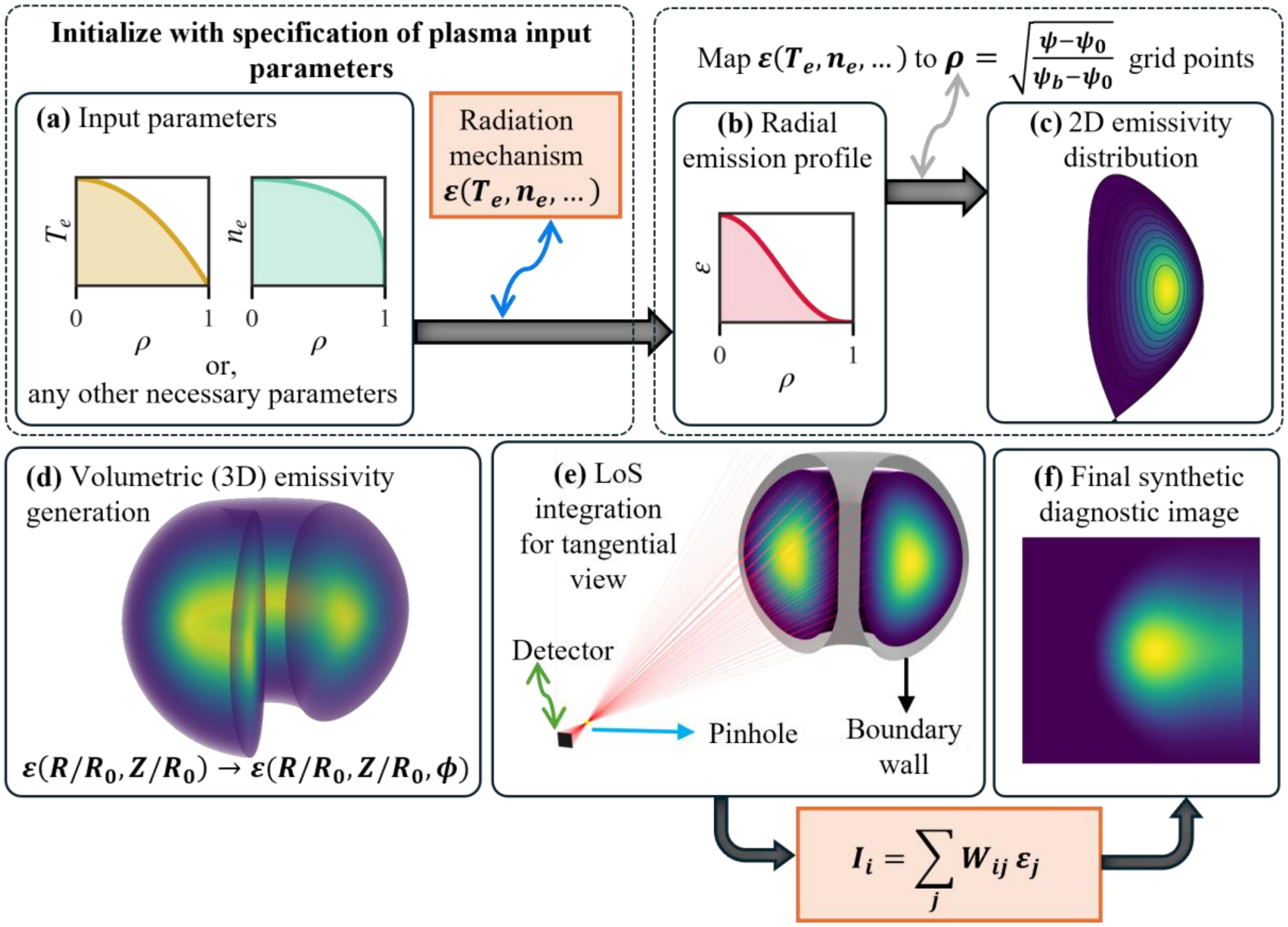

**Fig.4.** Diagrammatic representation of synthetic diagnostic pipeline.

Once the flux surface geometry is established, the SD framework proceeds according to the workflow illustrated in Fig.4.

### 2.1.1. Specification of Input Parameters

The procedure begins with specification of plasma input parameters as shown in step (a) of Fig.4, such as electron temperature($T_e$) and density($n_e$), along with auxiliary quantities such as $Z_{eff}$, impurity concentration etc. The parameters with spatial dependence are expressed as a function of one-dimensional (1D) normalized radius $\rho$, i.e. independent of any tokamak geometry.

### 2.2.2. Radial (1D) Emission Profile Generation:

The specified plasma parameters are used to compute 1D emissivity profile $\varepsilon(\rho)$ consistent with physical radiation mechanism described in subsection 1.1 and 1.2. Alternatively, the framework allows user defined emission profiles designed mathematically to mimic specific plasma dynamics. This 1D emissivity profile is of particular interest because it reveals how emissivity varies purely as a function of input parameters before any geometric constraint is applied and corresponds to step (b) of Fig.4.

### 2.2.3. Two-dimensional (2D) Emissivity Construction

This radial dependency is then extended to 2D by replacing $\rho$ with $\rho(R/R_0, Z/Z_0)$ defined according to (4). This mapping assigns an emissivity value to every grid point $(R/R_0, Z/Z_0)$ in the poloidal plane based on the flux surface to which that point belongs, effectively transferring the 1D emission physics onto the 2D spatial domain while preserving flux surface consistency. The resulting emissivity distribution $\varepsilon(R/R_0, Z/Z_0)$ captures the geometric effects of the magnetic equilibrium including elongation, triangularity and the Shafranov shift, which are absent in the 1D radial representation and shown in step (c). Emissivity outside the LCFS is set to zero.

### 2.2.4 Three-dimensional (3D) / Volumetric Emissivity Construction

Here, the procedure of generating 3D emissivity or emissivity at any point in space $(x, y, z)$ and conversion to cylindrical coordinates $(R, \phi, Z)$ is kept general, not in terms of normalized coordinates $(R/R_0, Z/Z_0)$. Because the analytic GS solver provides the solution in terms of $(R/R_0, Z/Z_0)$, in the other sections and subsections the normalized convention has been used. Under the assumption of axisymmetric, any point $(x, y, z)$ in 3D can be transformed into cylindrical $(R, \phi, Z)$ co-ordinate by $R = \sqrt{(x^2 + y^2)}$ and $Z = z$. If $0 \leq \rho(R, Z) \leq 1$:

$$\varepsilon(x, y, z) = \varepsilon(R, Z, \phi) = \varepsilon\{\rho(R, Z)\} \tag{15}$$

But the situation is different in presence of the perturbed field due to magnetic islands and their dependencies on $\phi$ and $\theta$. As perturbed emissivity (9), has a radial and an angular part associated with it, once $(R, Z)$ is found and if $\rho(R, Z)$ is bounded between 0 to 1, the poloidal angle relative to magnetic axis $(R_{mag}, Z_{mag})$ is obtained as:

$$\theta = tan^{-1}(Z - Z_{mag}, R - R_{mag}) \tag{16}$$

Toroidal angle on the other side is found by:

$$\phi = tan^{-1}(y, x) \tag{17}$$

Then in this case,

$$\varepsilon(x, y, z) = \varepsilon(R, \phi, Z) = \varepsilon\{\rho(R, Z), \theta(R, Z), \phi\} \tag{18}$$

This 3D emissivity acts as a virtual emitting source confined within the boundary defined by LCFS.

### 2.2.5. LoS Integration

Synthetic imaging signals are obtained through LoS integration of the volumetric emissivity along the LoS of the detector pixels as shown in step (e) of Fig. 4. This step constitutes the final and most crucial component in the forward model. The diagnostic configuration explicitly includes detector geometry, camera placement, and a pinhole placement that defines the viewing geometry. In this present study, a tangentially viewing 2D camera module of $512 \times 512$ pixels is considered but can be changed accordingly. The LoS integration follows the standard numerical procedure discussed in[22]. It accumulates contribution of each pixel by summing up emissivity in finite steps where at each step, $j(x, y, z)$, the emissivity, $\varepsilon_j$, can be obtained from the 3D emissivity distribution $\varepsilon(R/R_0, Z/Z_0, \phi)$, discussed above. The resulting synthetic image on detector plane or the measured intensity can be written as:

$$I_i = \sum_j W_{ij} \varepsilon_j \tag{19}$$

$I_i$ is the measured intensity, $W_{ij}$ is the geometric factor or contribution of $i^{th}$ LoS at $j^{th}$ location. Additionally, physical blocking of rays is explicitly considered within the LoS integration step to include the effect of central stack(CS) within spherical tokamaks. A cylindrical geometry is considered to represent the CS. The LoS integration stops if the ray hits the CS for realistic representation of synthetic diagnostic image.

# 3. RESULTS AND DISCUSSIONS

The synthetic diagnostic (SD) framework developed in this work is applied to the spherical tokamak equilibrium shown in Fig.3, to evaluate its capability in producing diagnostic observation under different radiation mechanisms. The results are organized into three representative scenarios each highlighting different aspects of this forward modelling framework. First one is a plasma equilibrium, focusing on Bremsstrahlung radiation in SX region of EM spectrum. Next, line radiation in presence of impurities is analysed to demonstrate the capability of the framework to simulate radiation arising from bound-bound electronic transitions. Finally, a perturbed scenario with magnetic island structures is evaluated for different mode numbers.

## 3.1. Equilibrium Plasma Phase

First, the framework was implemented using the parabolic electron temperature and density profiles as shown in Fig. 5(a), to model Bremsstrahlung emission assuming a $Z_{eff}$ value of 3.2 and photons of energies in the range $0.1 \leq E_{ph} \leq 35$ keV, corresponding to the wavelength range $0.035 \leq \lambda_{ph} \leq 12.4$ nm. Figure 4(b) illustrates the radial distribution of the generated emissivity profile, $\varepsilon_b(\rho)$. As expected from the relationship defined in (5), the emissivity peaks in the core where $n_e$ and $T_e$ are highest, dropping off smoothly towards the LCFS.

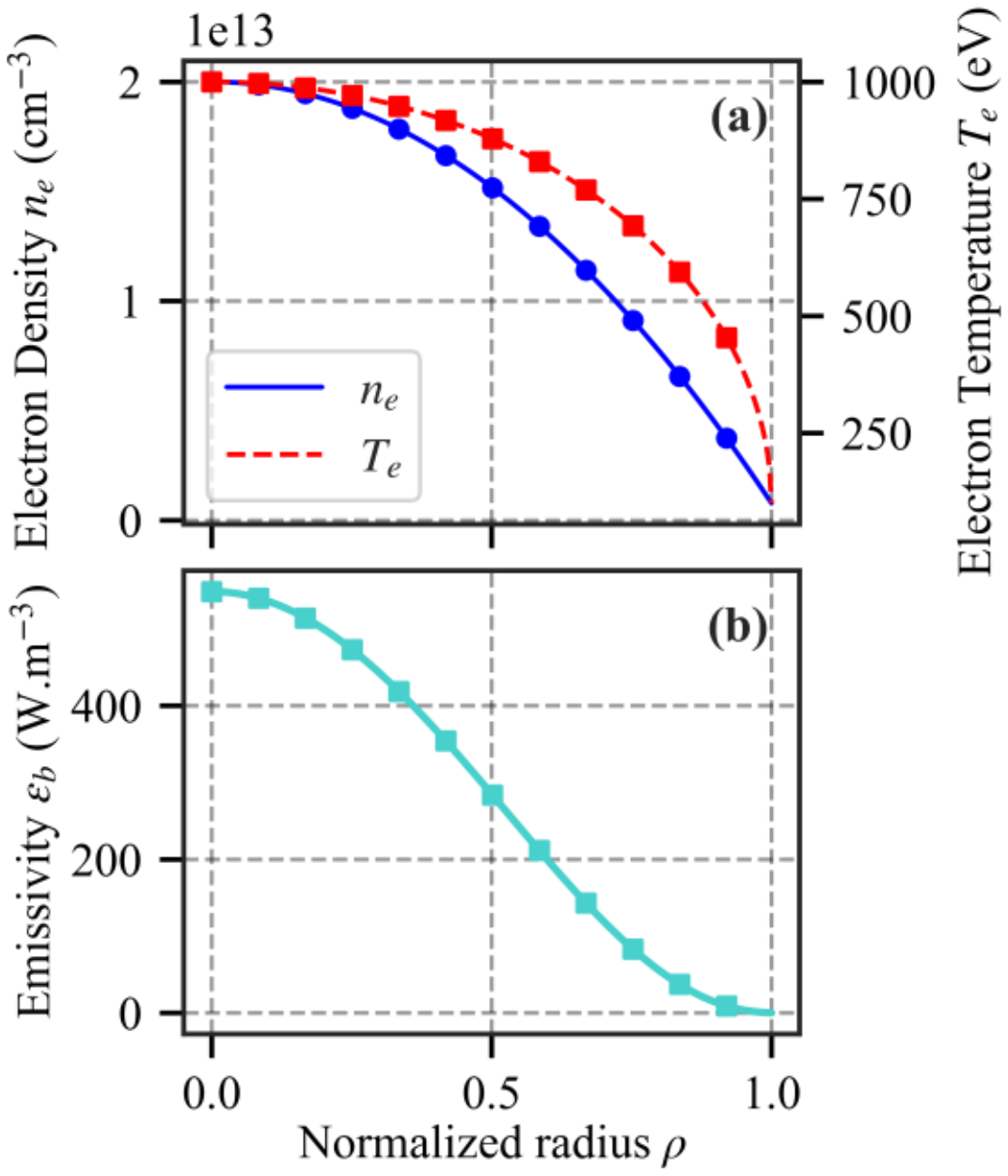

**Fig.5.** a) Radial profile of electron temperature and density. b) Radial profile of generated bremsstrahlung emissivity.

This results in a characteristic emissivity distribution following the flux surfaces, shown in Fig.6(a). The flux surfaces are overlaid for reference, visually confirming the correct mapping of scalar plasma parameter, $\varepsilon_b$, onto it. Figure 6(b) and (c) represents the corresponding synthetic image or imaging diagnostic (ID) data. Figure 6(b) is the slight off centre view, while 6(c) is the full view synthetic image. Figure 6(d) represents the synthetic image for the camera with $32 \times 32$ pixels. The integration of line-of-sight (LoS) through the plasma volume results in maximum intensity along the ray paths that traverse the chord through core, illustrating sensitivity of SX diagnostics to electron temperature and density for the considered energy range and as evident from two views and resolutions. Furthermore, the physical blocking of rays by the central stack (CS) are accurately captured in the final synthetic images.

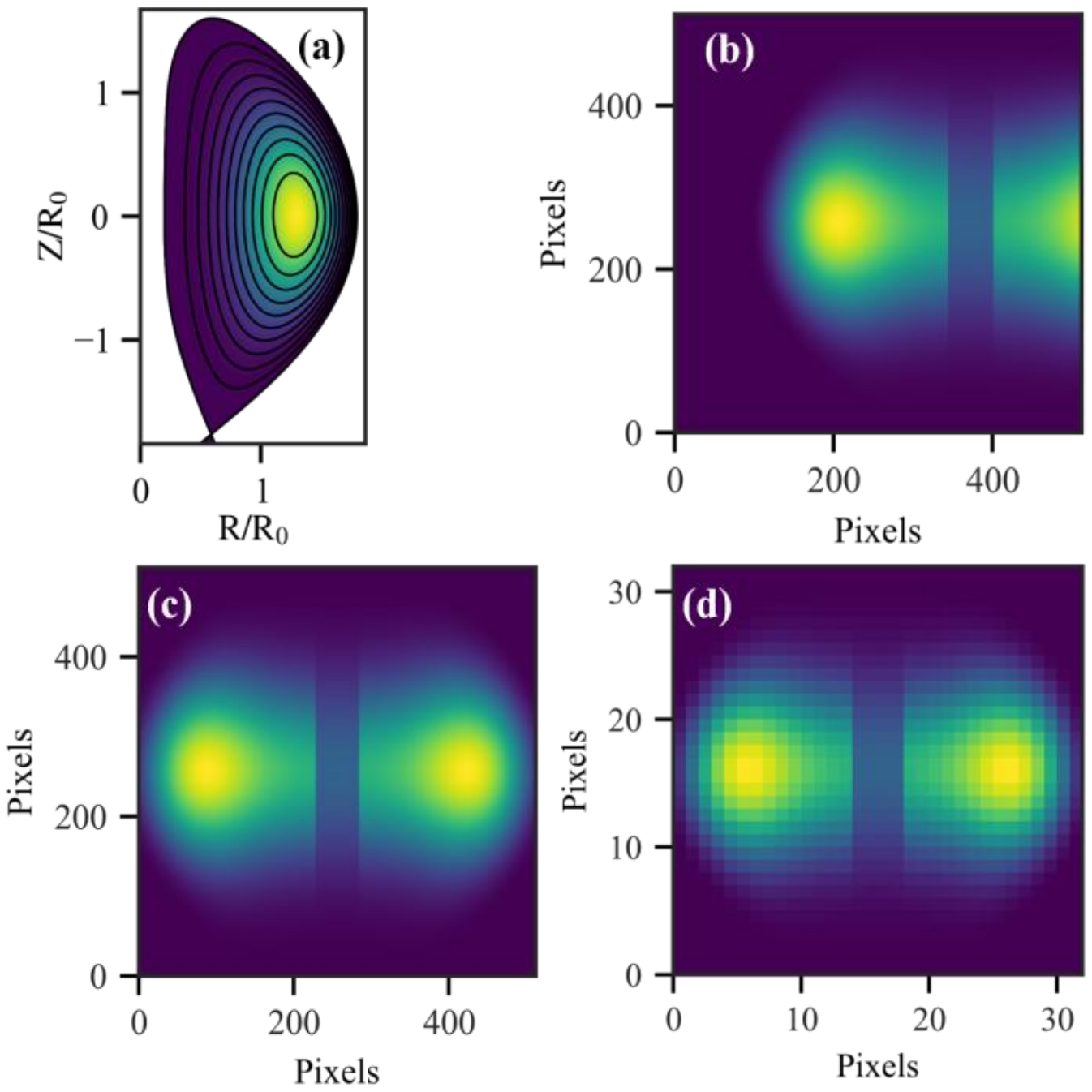

**Fig.6.** a) Two-dimensional emissivity distribution on poloidal plane and b) the corresponding synthetic image c) full view synthetic image d) full view synthetic image with 32×32 pixels.

Figure.6(b), (c) and (d) is the synthetic representation of experimental measurement, while Fig.6(a), by contrast, represents plasma emissivity distribution of such measurements that is obtained through inversion techniques. The latter one is of particular diagnostic interest and provide useful information about plasma properties, location of magnetic axis, Shafranov shift etc. The normalized radial location of magnetic axis from the magnetic equilibrium solver is $R/R_0 = 1.3$, where normalized magnetic flux i.e. $(\psi - \psi_0)/(\psi_b - \psi_0)$ is zero. This is also verified from 2D emissivity distribution. The emissivity values are evaluated along the horizontal line at $Z/R_0 = 0$, indicated by the red dashed line in Fig.7(a).

The profile also peaks at $R/R_0 = 1.3$, coinciding with the magnetic axis location identified from magnetic equilibrium, having a peak value of 548.46 $W.m^{-3}$ as shown in Fig.7(b). This also confirms correct mapping of 1D emissivity profile to the flux surface geometry.

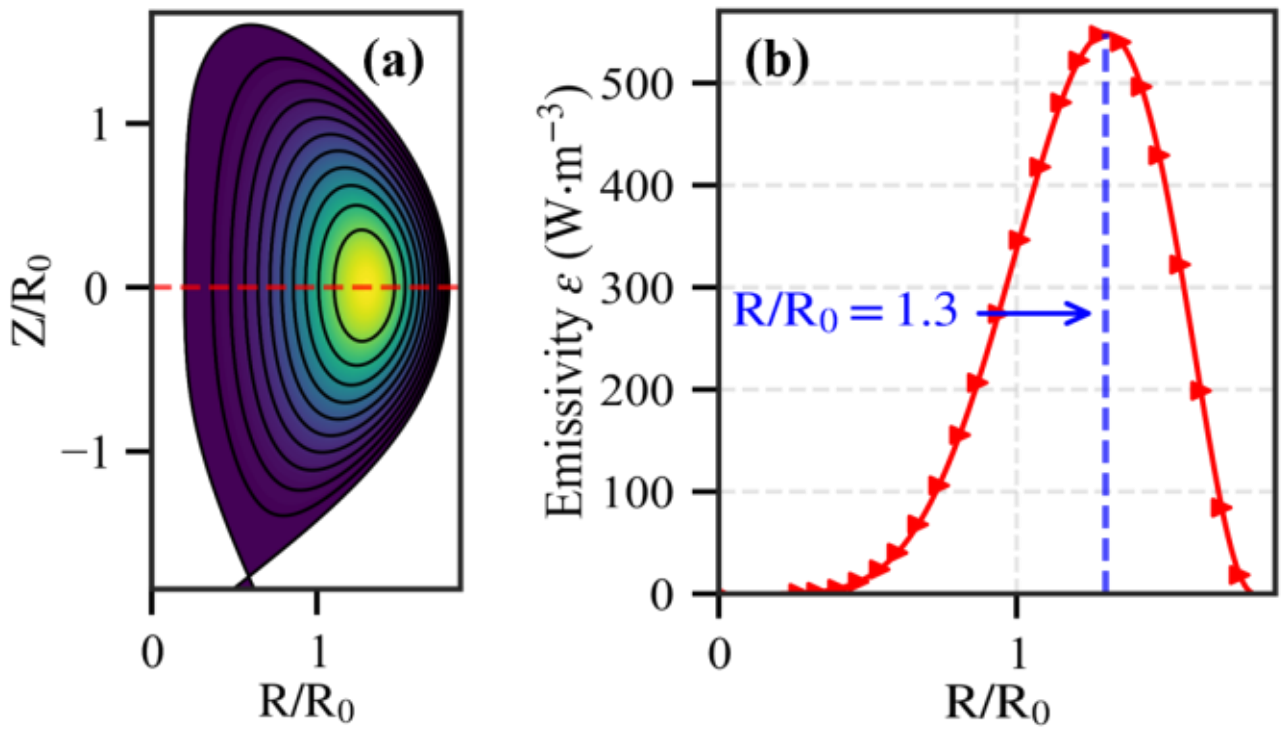

**Fig.7.** a) Poloidal emissivity distribution b) Radial emissivity profile along the $Z/R_0 = 0$ horizontal line.

## 3.2. Impurity Line Radiation

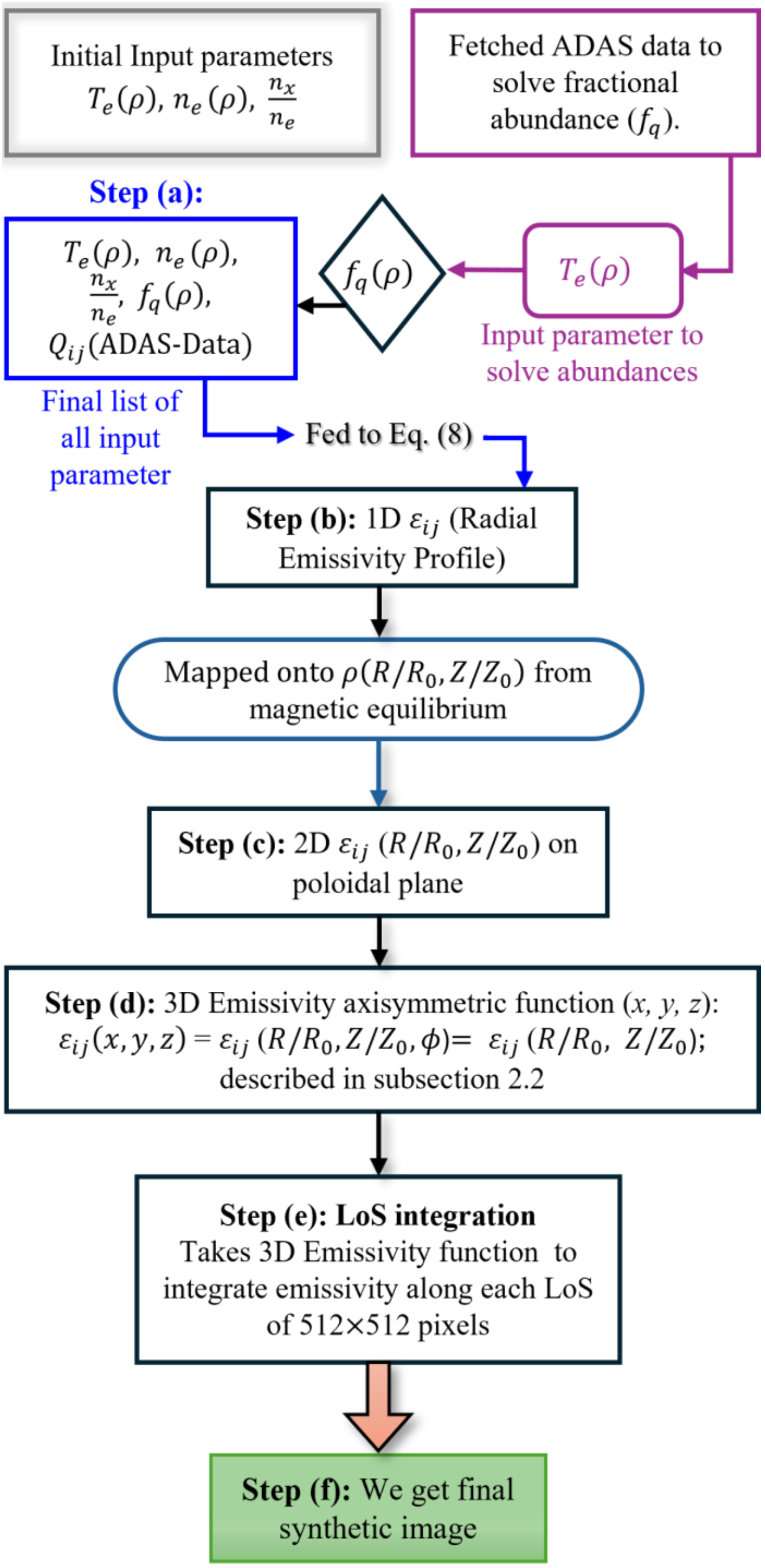

**Fig.8.** Workflow of synthetic image generation for line radiation due to impurities.

The complete workflow of the procedure for generating the synthetic images in presence impurities within the tokamak plasma is illustrated in Fig.8. The procedure is same as discussed in subsection 2.2. First of all, the input parameters needed to generate radial (1D) emissivity profile are collected, including fractional abundances of ionization states of the impurities. The specific parameters and the results are discussed below.

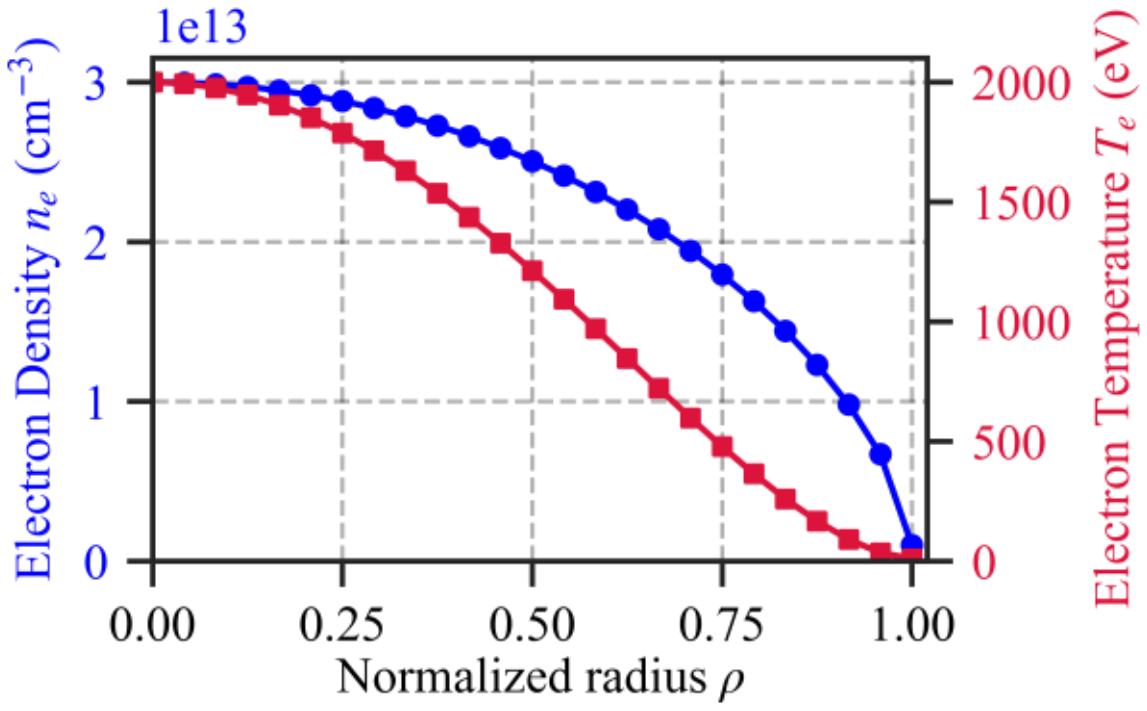

**Fig.9.** Radial temperature and density profile

The electron temperature ($T_e$) and density ($n_e$) profiles used to simulate line radiation are shown in Fig.9. In this work, light-Z impurities such as carbon and oxygen are considered with concentration of 3% and 1% respectively. Using atomic data from the ADAS database, the fractional abundance of different ionization states was evaluated as a function of the normalized radius, $\rho$, for the given electron temperature profile. For the considered temperature range, the dominant ionization states are $C^{5+}$(CVI) and $O^{7+}$(OVIII). Their corresponding fractional abundances as a function of $\rho$ are shown in Fig.10(a) and (b).

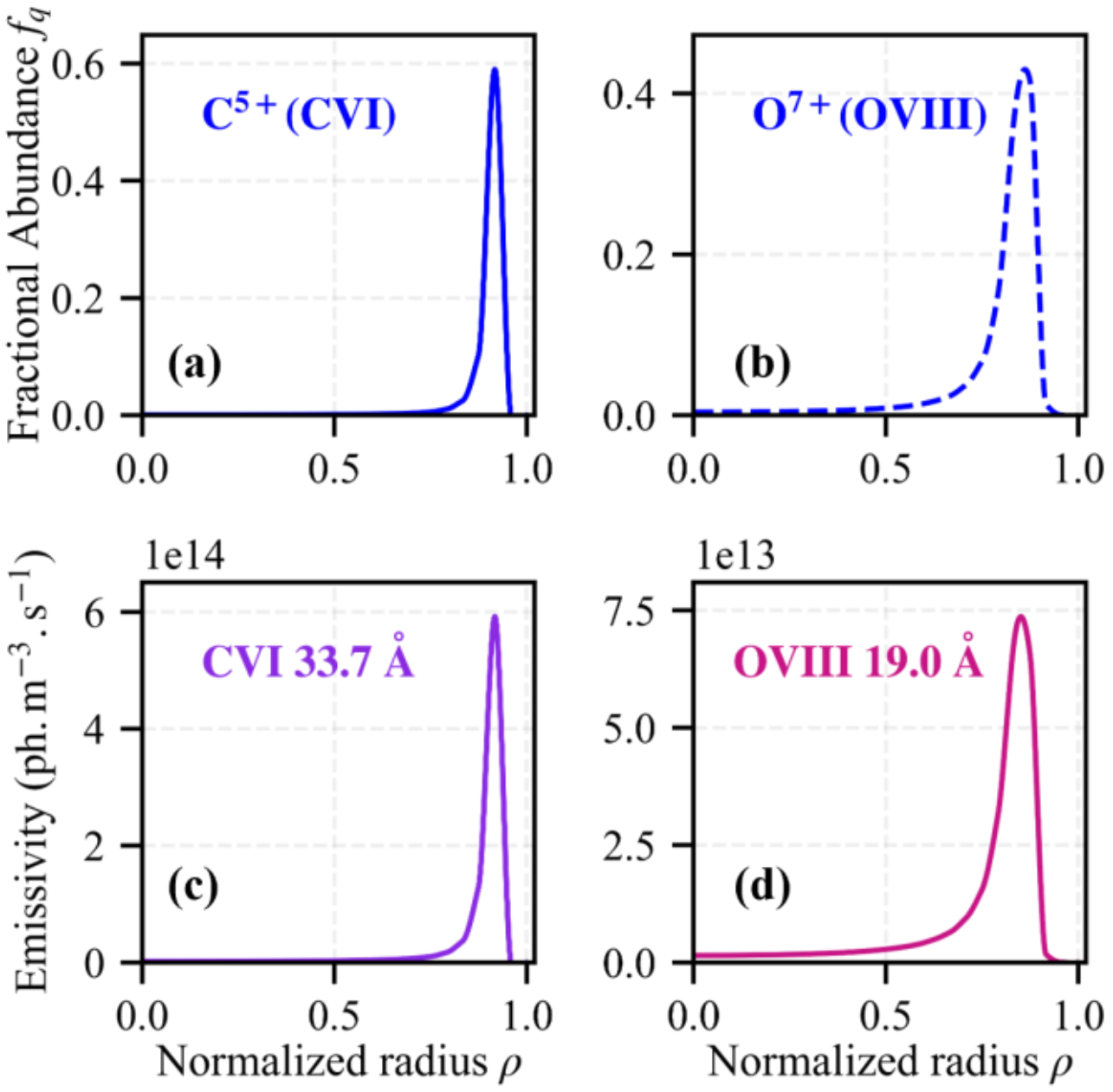

**Fig.10.** Radial profiles of fractional abundances and emissivity. a) fractional abundance of $C^{5+}$ b) fractional abundance of $O^{7+}$ c) emissivity of CVI(33.7 Å) line radiation d) emissivity of OVIII(19Å) line radiation.

The CVI ion fraction peaks at relatively lower temperatures i.e. 84.99 eV, whereas it reaches a maximum for OVIII at 212.20 eV, due higher ionization potential of OVII (OVII→ OVIII). Accordingly, the prominent emission lines considered are CVI(33.7 Å) and OVIII(19Å). Since fractional abundance is strongly dependent on temperature, these emission lines originate from different regions of the plasma. The corresponding radial emissivity profiles generated using (8). The CVI emission line is localized in comparatively lower temperature regions, producing a sharp emissivity peak near the plasma edge at $\rho = 0.916$ as shown in Fig.10(c). In contrast, the OVIII emission exhibits slightly broader distribution with a shifted peak towards the plasma core i.e. at $\rho = 0.857$ because OVIII ions are more abundant at higher temperatures than CVI and shown in Fig.10(d).

The resulting 2D emissivity distributions on the poloidal plane reflects the same behavior. As shown in Fig.11(a), CVI emission line remains strongly localized near to the plasma edge, whereas OVIII emission line is shifted inward towards the plasma core and exhibits a border spatial distribution as shown in Fig.11(c). These emissivity distributions produce distinct signatures in the corresponding synthetic imaging diagnostic data. The resulting synthetic ID data for the CVI(33.7 Å) and OVIII(19 Å) lines clearly demonstrate these differences, with the CVI emission remaining edge localized while the OVIII emission extends further toward the plasma core as shown in Fig.11(b) and (d), respectively.

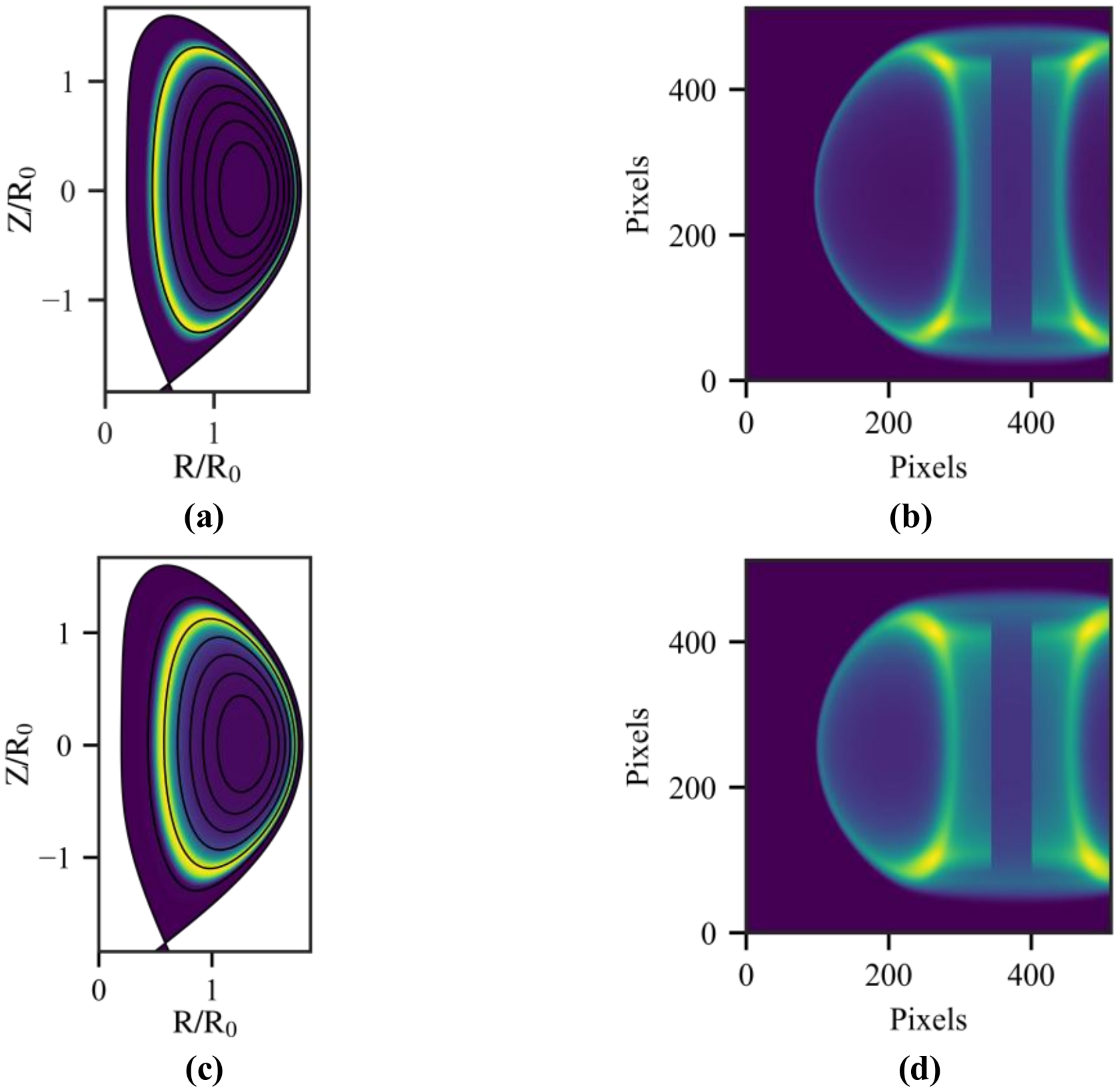

**Fig.11.** Two-dimensional emissivity distributions and corresponding synthetic images. a) CVI line emission from poloidal plane and b) the corresponding synthetic image; c) OVIII line emission from poloidal plane and b) the corresponding synthetic image.

## 3.3. Perturbed Plasma Phase

To evaluate the diagnostic capability for distinguishing between different perturbations, magnetic island (MI) structures were introduced using the perturbation model described by (9). The radial safety factor profile assumed here is $q(\rho) = q_b\rho/[1 - (1 - \rho)^{q_b+1}]$, which determines the radial location of rational surfaces and, consequently, the position of MIs. Here, $q_b$ denotes the safety factor at LCFS and is fixed to $q_b = 4.5$ for all the cases considered here.

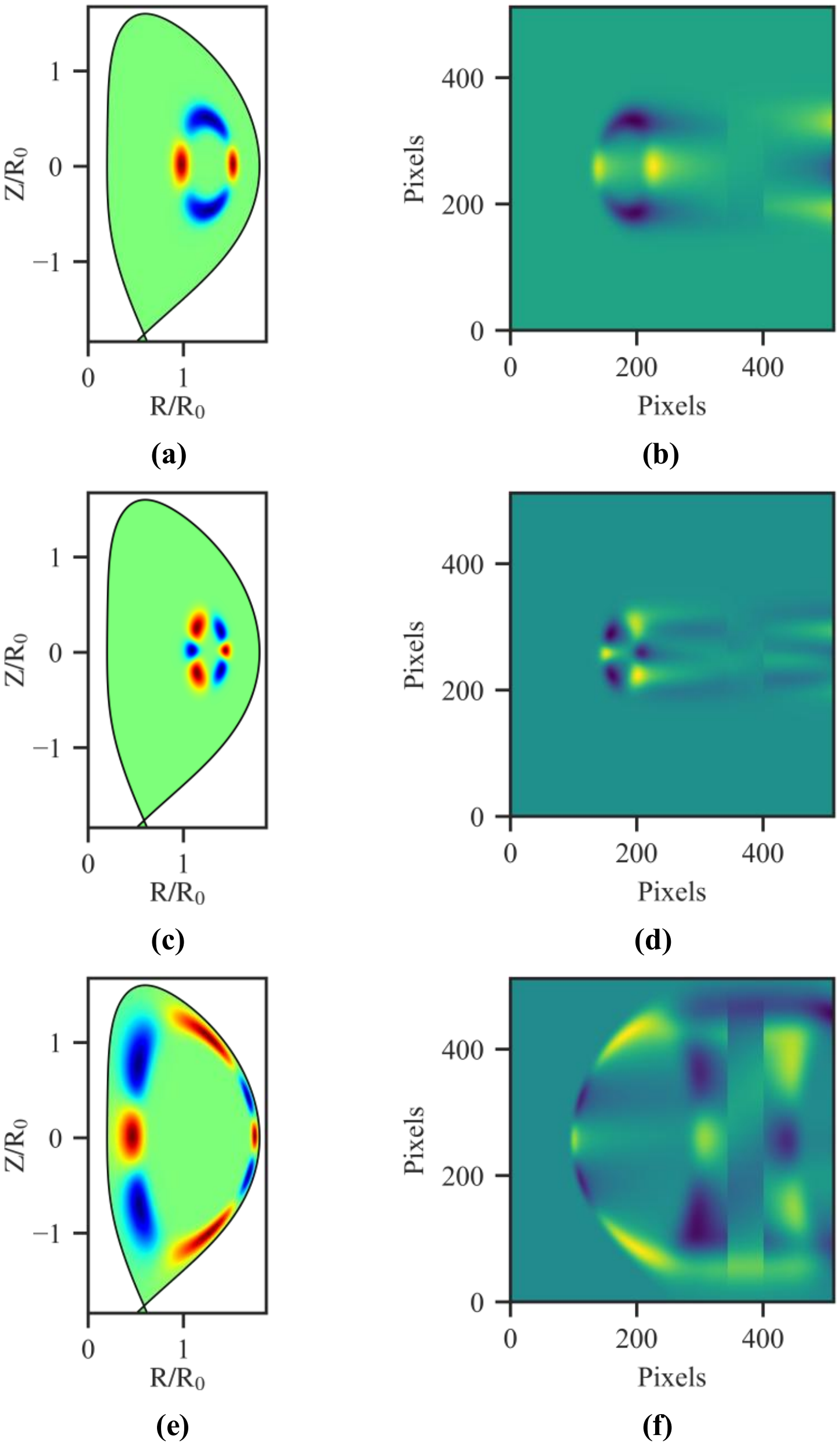

**Fig.12.** Two-dimensional emissivity distributions at $\phi = 0^{\circ}$ poloidal planes and corresponding synthetic images from volumetric emissivity for different ($m$,$n$) modes: (a,b) (2,1), (c,d) (3,2), and (e,f) (4,1).

Three different cases were simulated to assess the diagnostic sensitivity to mode helicity: Case I$(m = 2, n = 1)$, Case II $(m = 3, n = 2)$, and Case III $(m = 4, n = 1)$. For each configuration, the island position was obtained from $q(\rho)$ using the rational surface condition $q(\rho_{m/n}) = m/n$, yielding $\rho_{2/1} = 0.42$, $\rho_{3/2} = 0.28$, $\rho_{4/1} = 0.89$. With these locations, for a fixed island width $\Delta\rho = 0.1$ for all modes, the resulting 2D emissivity distributions for a single poloidal plane at $\phi = 0^{\circ}$ are shown in Fig.12(a), (c), and (e). These 2D emissivity distributions exhibit localized perturbation along the rational surfaces. Presence of MIs modulates the SX signals. To isolate the effect of these non-axisymmetric perturbations, background emissivity in 2D emissivity distributions were set to zero in the forward model, so that can be used as perturbation for a given background emissivity distribution. The resulting synthetic images show distinct spatial intensity features correspond to the underlying mode structures, as shown in Fig.12(b), (d) and (f), demonstrating sensitivity to mode helicity.

Furthermore, as evident from this study, a tangentially viewing camera can capture the characteristic toroidal evolution of magnetic islands across the field of view (FoV). As illustrated in Fig.13, the island structures exhibit a clear clockwise evolution around the central stack. The evolution of localized perturbations is highlighted by the marked regions, which track the toroidal displacement of the island as it propagates through FoV. These observations demonstrate the capability of the framework to capture dynamic perturbations and predict diagnostic signatures without physical diagnostics.

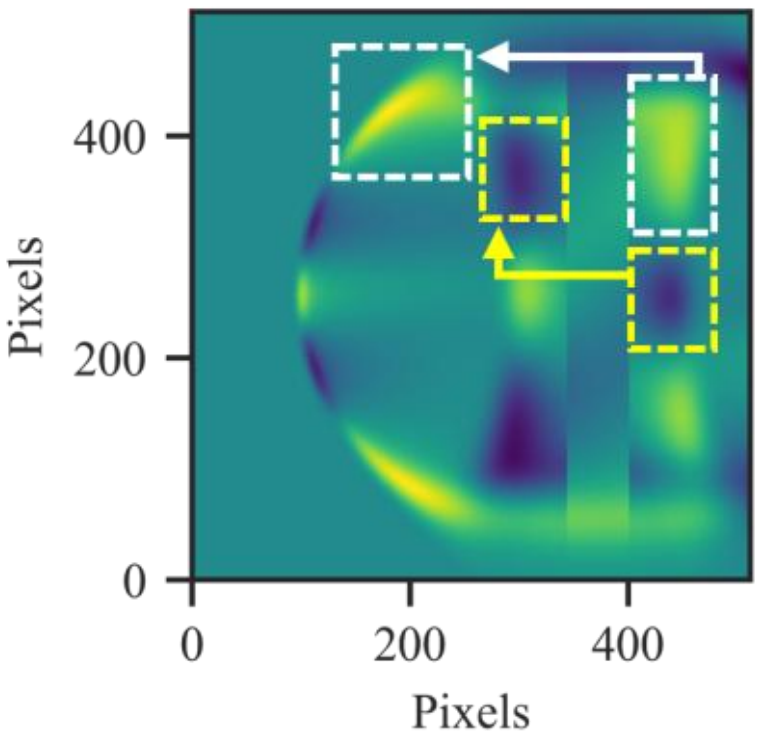

**Fig.13.** Toroidal evolution of magnetic islands captured by 2D tangentially viewing camera

## 4. CONCLUSION

We have successfully developed a synthetic diagnostic framework to simulate line-integrated 2D imaging signals for tangential plasma view. The framework establishes a physics-constrained forward modelling pipeline from plasma parameters to detector images. It can take experimental, plasma simulated, or user defined data as input parameter. Although the framework is applied to spherical tokamak equilibrium, it is formulated in terms of magnetic equilibrium information, thus independent of any machine configuration and directly extensible to conventional tokamak configuration. It successfully integrates Bremsstrahlung radiation and impurity line radiation from different impurity ions due to electron impact excitation, each producing distinct signatures in the synthetic images. Bremsstrahlung emission in the soft X-ray region peaks at the magnetic axis, and synthetic images show sensitivity to plasma parameters, which will help identify the location of magnetic axis and Shafranov shift. Virtual modification of camera resolution and viewing geometry, demonstrated here for Bremsstrahlung radiation, will further enable evaluation of viewing constraints on reconstruction quality without physical diagnostics. Non-axisymmetric perturbations associated with magnetic islands produce characteristic mode-dependent features in the resulting synthetic images. Thus, by providing a perturbation distribution as reference and the corresponding synthetic image, the framework will facilitate reliability of any reconstruction algorithm and proposed diagnostic to resolve these spatial features. The proposed framework provides a flexible and controlled platform for generating synthetic imaging signal, which can be used for reconstruction algorithm development, evaluation, and validation.

## 5. FUTURE WORK

In future, this synthetic diagnostic framework will be employed for reconstruction studies and inversion algorithm development. To further enhance the physical and geometric fidelity, the framework will be upgraded to include detector response, additional radiation processes such as charge-exchange and recombination radiation, and 3D boundary wall information for accurate representation of ray blocking by the central stack for different machines. Synthetic images will be generated from experimental data for comparative studies with experimentally obtained images, and the effects of different camera resolutions and viewing constraints on reconstruction will be evaluated further

## Disclosures:

**Acknowledgments:** Riddhiman Mondal is thankful to the IITR Institute Assistantship.

**Author contributions:** Riddhiman Mondal: Writing, Methodology, Simulation, Code writing; Shishir Purohit: Methodology, Writing, Supervision; Mayank Goswami: Methodology, Writing, Supervision; M.K. Gupta: Resources.

**Data availability:** Data will be provided on request.

## Declarations:

**Conflict of interest:** The authors declare no conflict of interest.

**Ethics approval and consent to participate:** Not required/applicable.

**Consent for publication:** All authors have read the manuscript and provided their consent after significant contribution.